\pdfoutput=1
\documentclass[conference,compsoc]{IEEEtran}

\usepackage[nocompress]{cite}
\usepackage[T1]{fontenc}
\usepackage{amsmath,amssymb,amsthm}
\usepackage{mathtools}
\usepackage{graphicx}
\usepackage{booktabs}
\usepackage{multirow}
\usepackage{xspace}
\usepackage[table]{xcolor}
\usepackage{algorithm}
\usepackage[noend]{algpseudocode}
\usepackage{siunitx}
\usepackage[caption=false,font=normalsize,labelfont=sf,textfont=sf]{subfig}
\usepackage{url}
\usepackage[hidelinks]{hyperref}
\usepackage[capitalise,nameinlink]{cleveref}

\graphicspath{{figures/}}

\theoremstyle{plain}
\newtheorem{theorem}{Theorem}

\theoremstyle{definition}

\theoremstyle{remark}

\crefname{algorithm}{Algorithm}{Algorithms}
\crefname{appendix}{Appendix}{Appendices}

\newcommand{\eps}{\varepsilon}
\newcommand{\dgauss}{\delta_{\mathrm{G}}}   %
\newcommand{\dtau}{\delta_{\tau}}           %

\newcommand{\prefix}{p}                     %
\newcommand{\cnt}[1]{c(#1)}                 %
\newcommand{\noisycnt}[1]{\tilde{c}(#1)}    %
\newcommand{\kcap}{k}                       %
\newcommand{\thr}{\tau}                     %
\newcommand{\noise}{\sigma}                 %
\newcommand{\Out}{O}                        %
\newcommand{\Gauss}{\mathcal{N}}

\newcommand{\sysname}{\mbox{DP-Prefix}\xspace}

\newcommand{\ExpDeltaExponent}{1.1\xspace}
\newcommand{\ShareTenTool}{33.9\%\xspace}
\newcommand{\ShareTenRag}{31.5\%\xspace}
\newcommand{\ShareTenMiro}{19.8\%\xspace}
\newcommand{\ShareTenConv}{4.2\%\xspace}
\newcommand{\ShareTenArt}{3.4\%\xspace}
\newcommand{\ShareTenWild}{1.7\%\xspace}
\newcommand{\ShareTenOasst}{7.3\%\xspace}

\newcommand{\EvHitMiroUngatedSmall}{26.4}
\newcommand{\EvHitMiroUngatedLarge}{76.2}
\newcommand{\EvHitMiroPrivateSmall}{6.5}
\newcommand{\EvHitMiroPrivateLarge}{73.7}
\newcommand{\EvGainMiroMin}{14.4}
\newcommand{\EvGainMiroMax}{29.4}
\newcommand{\EvGainToolMin}{30.6}
\newcommand{\EvGainToolMax}{33.4}
\newcommand{\EvGainRagMin}{15.7}
\newcommand{\EvGainRagMax}{17.9}
\newcommand{\EvTrailMiroMin}{0.7}
\newcommand{\EvTrailMiroMax}{6.2}
\newcommand{\EvTrailToolMax}{17.0}
\newcommand{\EvTrailRagMin}{9.9}
\newcommand{\EvTrailRagMax}{13.9}
\newcommand{\EvTrailToolTrailingMin}{0.9}
\newcommand{\EvGainAllMax}{33.4}
\newcommand{\EvTrailLargeLo}{0.7}
\newcommand{\EvTrailLargeHi}{17.0}
\newcommand{\EvHitKeepAllMean}{78}
\newcommand{\EvHitMiroSharedDPMin}{14.9}
\newcommand{\EvHitMiroSharedDPMax}{15.4}
\newcommand{\EvHitToolPrivateMin}{0.6}
\newcommand{\EvHitToolPrivateMax}{1.7}
\newcommand{\EvHitToolUngatedMin}{33.4}
\newcommand{\EvHitToolUngatedMax}{52.2}
\newcommand{\EvHitToolSharedDPMin}{28.2}
\newcommand{\EvHitToolSharedDPMax}{33.3}
\newcommand{\EvHitRagPrivateMin}{0.2}
\newcommand{\EvHitRagPrivateMax}{5.8}
\newcommand{\EvHitRagUngatedMin}{30.2}
\newcommand{\EvHitRagUngatedMax}{31.5}
\newcommand{\EvHitRagSharedDPMin}{16.2}
\newcommand{\EvHitRagSharedDPMax}{16.5}
\newcommand{\EvUserMiroMin}{13.3}
\newcommand{\EvUserMiroMax}{73.9}
\newcommand{\EvUserToolMin}{31.7}
\newcommand{\EvUserToolMax}{36.2}
\newcommand{\EvUserRagMin}{16.5}
\newcommand{\EvUserRagMax}{20.1}
\newcommand{\EvTtftMeanSpeedupMiro}{1.08}
\newcommand{\EvTtftMeanSpeedupTool}{16.13}
\newcommand{\EvTtftMeanGapTool}{2.28}
\newcommand{\EvTtftMeanSpeedupRag}{31.61}
\newcommand{\EvTtftMeanGapRag}{1.34}
\newcommand{\EvTtftMeanSpeedupLo}{1.08}
\newcommand{\EvTtftMeanSpeedupHi}{31.61}
\newcommand{\EvTtftMeanGapHi}{2.28}
\newcommand{\EvLatSpeedupMiro}{1.06}
\newcommand{\EvLatGapMiro}{1.02}
\newcommand{\EvLatSpeedupTool}{5.56}
\newcommand{\EvLatGapTool}{1.90}
\newcommand{\EvLatSpeedupRag}{2.65}
\newcommand{\EvLatGapRag}{1.46}
\newcommand{\EvLatSpeedupLo}{1.06}
\newcommand{\EvLatSpeedupHi}{5.56}
\newcommand{\EvLatGapPct}{90}
\newcommand{\EvTtftNoShareHi}{77.16}
\newcommand{\EvLatNoShareHi}{10.55}
\newcommand{\EvALatSpeedupLo}{2.0}
\newcommand{\EvALatSpeedupHi}{6.3}
\newcommand{\EvATtftMeanSpeedupLo}{7.0}
\newcommand{\EvATtftMeanSpeedupHi}{20.7}
\newcommand{\EvALatGapLargeLo}{1.0}
\newcommand{\EvALatGapLargeHi}{1.9}
\newcommand{\EvATtftMeanGapLargeLo}{1.0}
\newcommand{\EvATtftMeanGapLargeHi}{5.8}
\newcommand{\EvFidPairs}{260}

\newcommand{\head}[1]{\vspace{2pt}\noindent\textbf{#1}}

\begin{document}

\title{\sysname: Differentially Private Prefix Cache Sharing on LLM Serving Systems}

\author{%
  \IEEEauthorblockN{Seokjin Hwang}
  \IEEEauthorblockA{The Pennsylvania State University\\
  seokjin.hwang@psu.edu}
  \and
  \IEEEauthorblockN{Kiwan Maeng}
  \IEEEauthorblockA{The Pennsylvania State University\\
  kvm6242@psu.edu}
}

\maketitle

\begin{abstract}
Prefix caching allows large language model (LLM) serving systems to reuse key-value (KV) states
computed for previous queries, reducing redundant prefill computation. When the prefix cache is
shared across users, however, timing differences caused by cache hits can leak information about
one user's query to another. Existing defenses either isolate users, forfeiting cross-user reuse,
or rely on heuristics without formal privacy guarantees. We present \sysname, a differentially
private admission mechanism for shared prefix caches. \sysname builds on sparse histogram
mechanisms to bound the information of any individual query or user being leaked through the
shared cache state, providing formal query- or user-level differential privacy guarantees. To
improve utility under the noisy and limited signals exposed by the admission mechanism, \sysname
introduces several optimizations to prefix-cache management. Compared with isolating queries or
users (private but inefficient), \sysname improves cache utilization and reduces
time-to-first-token (TTFT) by up to \EvTtftMeanSpeedupHi{}$\times$, even under a strong privacy
setting of $\eps=1$ and $\delta=N^{-\ExpDeltaExponent}$ for $N$ queries. Compared with
unrestricted prefix sharing (efficient but not private), \sysname keeps, on average,
\EvHitKeepAllMean\% of the cache hits that unrestricted sharing achieves on published traces while providing formal privacy guarantees. We further show that even an attacker with exact knowledge of
the prefix-cache state cannot infer private information beyond what is permitted by the
differential privacy guarantee.

\end{abstract}

\section{Introduction}
\label{sec:intro}

\begin{figure}[t]
    \centering
    \includegraphics[width=\columnwidth]{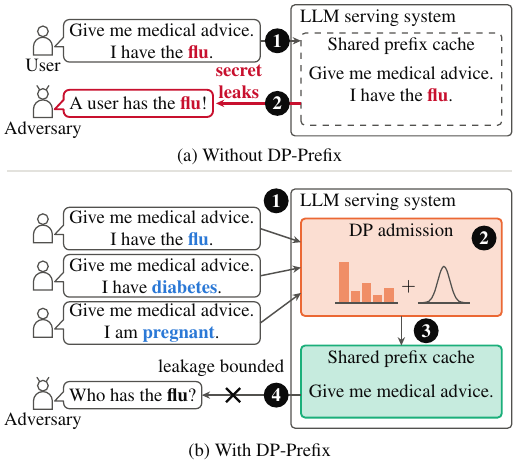}
    \caption{A shared prefix cache without (top) and with (bottom) \sysname. \sysname shares cached prefixes only when doing so does not harm the privacy of each query or user, with a formal differential privacy guarantee.}
    \label{fig:overview}
\end{figure}

\emph{Prefix caching} is a standard optimization in large language model (LLM) serving. By reusing the key-value (KV) states of a previously processed prompt prefix, a serving engine can skip redundant prefill computation and reduce time-to-first-token (TTFT)~\cite{qin2025mooncake}. However, this reuse creates a timing side channel. Because a cache hit  reduces TTFT, an adversary can time its own requests to test whether a guessed prefix is present in a cache shared with other tenants (Figure~\ref{fig:overview}(a)).
This threat has been reported in vLLM (CVE-2025-46570~\cite{vllm2025cve46570}), and similar leakage has been demonstrated in production~\cite{gu2025auditing} and academic settings~\cite{song2024earlybird,wu2025promptpeek,song2026provenance}.

The most common defense is to simply disallow cross-user prefix sharing~\cite{pang2024partitioning,vllm2025saltrfc,openai2026promptcaching}. However, this sacrifices the performance benefits of cross-user reuse and requires identical prefixes to be stored separately in each user's private cache, increasing memory consumption and causing more frequent cache eviction. Our evaluation (Section~\ref{sec:evaluation}) shows that mean TTFT and end-to-end latency can degrade by up to \EvTtftNoShareHi$\times$ and \EvLatNoShareHi$\times$, respectively, when cross-user sharing is fully disallowed. Other defenses rely on heuristics~\cite{chu2025safekv,wu2026cacheprune,pennas2026prefixwall}, but they can fail and provide no formal guarantee.

To address this gap, we introduce \sysname, which uses a differentially private (DP) admission mechanism to decide which prefixes may enter a shared cache (Figure~\ref{fig:overview}(b)) without noticeably hampering privacy. Based on the sparse histogram mechanism~\cite{google_thresholding_delta}, \sysname provides formal DP guarantees at either the query level (\sysname-Query) or user level (\sysname-User).
We further redesign the cache structure and management policy around this DP admission mechanism to recover as much reuse as possible while preserving the privacy guarantee.

Across multiple published traces, \sysname improves cache hit rate by up to {\EvGainAllMax}\% over a baseline that disables all cross-user reuse. These gains translate into \EvTtftMeanSpeedupLo--\EvTtftMeanSpeedupHi$\times$ lower mean TTFT and \EvLatSpeedupLo--\EvLatSpeedupHi$\times$ lower end-to-end LLM inference latency across our simulated experiments, and runs on two real A100 GPUs show the same trend (Section~\ref{sec:latency}). Compared with unrestricted sharing, which provides no privacy, \sysname trails by only {\EvTrailLargeLo--\EvTrailLargeHi}\% in cache hit rate at the largest cache size, resulting in at most \EvTtftMeanGapHi$\times$ mean TTFT slowdown and at most \EvLatGapPct\% higher end-to-end latency. In return, \sysname provides a formal differential privacy guarantee. Our evaluation shows that \sysname bounds an adversary's ability to infer whether a particular query or user contributed to the shared cache, and that even an unrealistically strong attacker cannot outperform the limit imposed by the privacy guarantee.
Our contributions are summarized below:

\begin{itemize}
    \item We introduce a DP-based admission mechanism that selectively admits prefixes to a shared cache while providing formal differential privacy guarantees in LLM serving systems (Section~\ref{sec:dp_admission}).
    \item We design several system optimizations around the DP admission mechanism to maximize the utility of the shared cache without weakening its privacy guarantees (Section~\ref{sec:sys}).
    \item Our evaluation shows that, across diverse traces and system configurations, \sysname provides an attractive trade-off between strong privacy and high system efficiency. We further show that even an unrealistically strong attacker cannot outperform the limit imposed by \sysname (Section~\ref{sec:evaluation}).
\end{itemize}

\section{Background and Motivation}
\label{sec:background}

\subsection{Prefix Caching in LLM Serving}
\label{sec:bg-caching}

An LLM serves each request in two phases. In the \emph{prefill} phase, it computes the key-value (KV) states for all tokens in the prompt. In the \emph{decode} phase, it generates the response one token at a time while reusing those KV states. The cost of prefill grows with prompt length and is a major contributor to time-to-first-token (TTFT), which measures the latency from when a request is submitted until the first response token is generated.

\emph{Prefix caching}~\cite{qin2025mooncake, zheng2024sglang} is a widely used technique for accelerating prefill and reducing TTFT.
Many prompts share long common prefixes, such as system prompts~\cite{ye2024chunkattention,wang2025kvcachewild}, few-shot examples~\cite{lin2024parrot,zheng2025batchllm}, tool definitions~\cite{openai2026promptcaching,srivatsa2025preble}, and retrieved documents~\cite{jin2025ragcache}, which are repeatedly included in new queries.
Prefix caching stores the KV states of such prefixes and reuses them across queries, allowing a query whose prompt begins with the same prefix to skip the corresponding portion of prefill.
A cached prefix can be reused only when the prompt matches it exactly from the beginning. Once a token mismatch occurs, reuse stops at that point, and the KV states for all subsequent tokens must be recomputed.

LLM serving systems typically identify reusable cached state at the granularity of fixed-size blocks~\cite{kwon2023vllm, zheng2024sglang}. A prompt is partitioned into blocks containing a fixed number of tokens, and cache reuse occurs only at block boundaries. Each block is associated with its preceding \emph{ancestor} blocks, allowing the system to verify that the cached prefix matches the prompt from the beginning.

\begin{figure}[t]
    \centering
    \includegraphics[width=\columnwidth]{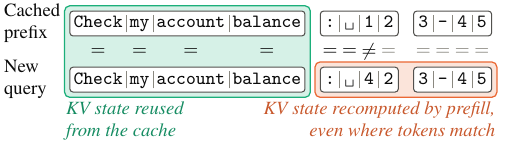}
    \caption{Operation of prefix cache.}
    \label{fig:prefix_cache}
\end{figure}

Figure~\ref{fig:prefix_cache} illustrates an example with a block size of four tokens. The first block of a new query exactly matches the corresponding cached prefix, resulting in a prefix \emph{hit}: its cached KV states can be reused. The next block does not match exactly, even though some tokens overlap, resulting in a \emph{miss}: its KV states cannot be reused. Once a miss occurs, all subsequent blocks also miss because their KV states depend on the preceding blocks. In this example, the third block is a miss even though it exactly matches the cached tokens, because the second block was a miss.

\subsection{Timing Side Channels in Prefix Caching}
\label{sec:bg-attacks}

Prefix caching makes a query's response time faster when its prefix is already in the cache, and the user
who sent the query can see this difference in time. When users share the same cache, a user can therefore learn whether another user recently sent a particular prefix by sending a guessed prefix and measuring the TTFT.
Alternatively, SGLang~\cite{zheng2024sglang} serves the query with a prefix hit first~\cite{wu2025promptpeek}, so one can send multiple queries and see the order of responses to infer a prefix hit instead of measuring TTFT.

Prior work has turned this observation into practical attacks. Song
et al.~\cite{song2024earlybird} and Wu et al.~\cite{wu2025promptpeek} recovered another user's query through measuring the TTFT or leveraging the order of the responses in SGLang, respectively. Zheng
et al.~\cite{zheng2024inputsnatch} used TTFT difference to recover what other users
asked a legal-advice service.
An audit of commercial APIs detected such potentially problematic cache sharing across users at seven providers, including OpenAI~\cite{gu2025auditing}.
vLLM acknowledged this side channel in a
security advisory (CVE-2025-46570)~\cite{vllm2025cve46570}.

\subsubsection{Existing Defenses and Their Limitations}
\label{sec:defenses}

The simplest defense is to stop sharing the cache across users. Pang et al.~\cite{pang2024partitioning} partitions the prefix cache by user and disallow any cross-user prefix sharing. vLLM adopted a similar approach to address CVE-2025-46570~\cite{vllm2025cve46570} by introducing a small decorator called a \emph{cache salt}, which permits prefix sharing only between requests with the same salt~\cite{vllm2025saltrfc}. This allows users to share prefixes only with trusted users (\emph{e.g.}, members of the same organization) or do not share them with anyone.
OpenAI similarly recommends partitioning the cache on a per-user basis~\cite{openai2026promptcaching}.

However, per-user or per-organization isolation has several drawbacks. First, isolation introduces performance and memory overheads. Users cannot benefit from reduced TTFT through cross-user cache hits, and identical prefixes must be stored separately in each user's cache, increasing the overall memory footprint. As we show in Section~\ref{sec:evaluation}, this additional memory usage can further degrade performance by causing useful KV states to be evicted.

Second, cache salt operates at query granularity and does not allow selectively sharing only part of a query. This significantly limits the benefits of prefix caching because, in many cases, only a portion of the query is sensitive. For example, system prompts~\cite{ye2024chunkattention,wang2025kvcachewild}, few-shot examples~\cite{lin2024parrot,zheng2025batchllm}, agent tool definitions~\cite{openai2026promptcaching,srivatsa2025preble}, and frequently referenced documents~\cite{jin2025ragcache} may be non-sensitive, while only the user's question that follows them requires protection. Cache salt cannot express such partial sharing, a limitation also noted by vLLM~\cite{vllm2025saltrfc}.

KVGov~\cite{addagada2026kvgov} allows users to manually specify which portions of a prompt may be shared, but this increases user burden and is prone to mistakes. Moreover, whether a prefix is sensitive can depend on the context. Consider the example in Figure~\ref{fig:overview}. If only one user asks a medical question, even sharing the prefix ``Give me medical advice.'' may harm that user's privacy by revealing that someone is seeking for a medical advice. If many users issue the same prefix, admitting it to the shared cache reveals much less about any particular user, because that same prefix will appear in the prefix cache even without that user anyways.
On a related note, Song et al.~\cite{song2026provenance} found incorrect use of salts in existing LLM serving implementations.

Finally, organization-level sharing does not prevent attacks by users within the same organization. This becomes particularly problematic in organizations with hierarchical access boundaries, where some information may need to remain confined to a specific team or subgroup.

Alternatively, SafeKV~\cite{chu2025safekv} and CachePrune~\cite{wu2026cacheprune} share only content that a detector judges to be non-sensitive. The detector may be based on operator-written rules or an LLM. These defenses are only as reliable as the detector itself: both hand-written rules and LLMs can make mistakes, so they cannot provide a fundamental privacy guarantee.

PrefixWall~\cite{pennas2026prefixwall} introduces a heuristic that prevents sharing when it detects a suspicious access pattern: when a user's queries repeatedly hit the first few blocks of another user's prefix but miss the remainder, it never declares a hit for the remainder, even when the user eventually sends a query that hits the remainder. This is to prevent attackers who know part of a victim's query and enumerate candidates to infer the rest. However, the heuristic protects only against specific attack patterns. It provides no protection if the attacker guesses the secret correctly on the first attempt, and it cannot protect the first block of a prefix.

\subsection{Differential Privacy}
\label{sec:bg_dp}

Differential privacy (DP)~\cite{dpbook} is a widely adopted privacy framework that provides a formal, worst-case guarantee.
DP has been deployed in several real-world systems, including the U.S. Census~\cite{census_dp}, Google's Gboard training~\cite{gboard_ftrl,gboard_ftrl2}, Apple's device analytics~\cite{apple_dp_deployment}, and Google Chrome's behavioral telemetry~\cite{chrome_rappor}.

\subsubsection{Definition}
We briefly introduce one of the most common variants, $(\epsilon,\delta)$-DP~\cite{dpbook}.
Define two datasets $\mathbf{D}$ and $\mathbf{D}'$ as \emph{neighboring} if they differ by the addition or removal of a single record.
A randomized mechanism $\mathcal{M}$ satisfies $(\epsilon,\delta)$-DP if, for every pair of neighboring datasets $\mathbf{D}$ and $\mathbf{D}'$ and every measurable set of outputs $\mathcal{S}$,
\[
    \Pr[\mathcal{M}(\mathbf{D}) \in \mathcal{S}]
    \le
    e^\epsilon \Pr[\mathcal{M}(\mathbf{D}') \in \mathcal{S}] + \delta.
\]
This guarantees that adding or removing a single record can change the probability of any observable output event only by a limited amount.
A smaller $\epsilon$ more tightly constrains this change and therefore provides stronger privacy; when $\epsilon=0$ (if we ignore $\delta$ for a moment), the output distribution is identical even when an arbitrary record is added or removed, providing perfect privacy to each record. The parameter $\delta$ allows this guarantee to fail with a small probability, and should therefore be chosen to be small.

There are many ways to achieve DP, and they commonly rely on the notion of \emph{sensitivity}. Sensitivity measures the worst-case change in a function's output, under a chosen norm (\emph{e.g.}, $\ell_1$ or $\ell_2$), when its input dataset is replaced by a neighboring dataset. DP mechanisms add randomness to the output, with larger sensitivity requiring more noise to achieve the same privacy guarantee~\cite{dpbook}.

\subsubsection{Properties of DP}
\label{sec:bg_dp_properties}

The privacy parameters of DP, $\epsilon$ and $\delta$, also have concrete operational interpretations. Prior work has shown that an $(\epsilon,\delta)$-DP guarantee bounds an attacker's ability to infer whether a particular record is present~\cite{dp_composition,nasr2021adversary,dong2022gdp}, or an attacker's ability to reconstruct information about an individual record~\cite{rero_bound1,rero_bound2,fil_guo, fano}.
In Section~\ref{sec:evaluation}, we show that by incorporating DP at the core of its defense mechanism, \sysname similarly provides a theoretical bound on the success rate of attacks against the shared prefix cache.

DP has two important properties: \emph{composition} and \emph{post-processing invariance}.
Composition states that, when multiple differentially private mechanisms are applied to the same data, their privacy losses accumulate in a controlled manner.
Post-processing invariance states that any computation applied to the output of a differentially private mechanism incurs no additional privacy loss. This allows us to perform downstream optimization inside the prefix cache without worrying about additional privacy loss (Section~\ref{sec:sys}).

When neighboring datasets differ by a single record, DP provides a privacy guarantee at the record level (\emph{record-level DP} or \emph{item-level DP}).
Alternatively, neighboring datasets can be defined to differ by all records associated with a single user, which gives a user-level privacy guarantee (\emph{user-level DP})~\cite{user_dp, user_dp1, user_dp2, user_dp3}. \sysname explores both item-level and user-level DP.

\section{Threat Model}
\label{sec:threat}

\sysname's goal is to hide the existence of potentially sensitive queries from an adversary who can inspect the contents of the prefix cache.
For example, an adversary who can send queries to the serving system and measure response times can infer whether a given set of tokens is already in the prefix cache. Such an adversary has been studied in recent prior works~\cite{chu2025safekv,pennas2026prefixwall} and is considered a realistic threat in many real-world systems~\cite{openai2026promptcaching, vllm2025cve46570}.
\sysname only defends against information leakage through the prefix cache. Information leakage through other channels is out of scope.

\sysname provides a theoretical guarantee against the strongest possible adversary, who can inspect the exact state of the prefix cache at any given moment. This naturally gives the same theoretical guarantee (and much stronger empirical protection) to strictly weaker and more realistic adversaries who can only imperfectly infer the prefix cache state.
We further assume that the adversary knows all design parameters of \sysname, except for its randomness, and can inject tokens to the prefix cache arbitrarily.

The core idea of \sysname is to decide which entries to admit into the prefix cache while providing a differential privacy (DP) guarantee.
\sysname supports two modes with different protection granularity: \sysname-Query and \sysname-User.
They correspond to record-level and user-level DP from Section~\ref{sec:bg_dp}.

\begin{figure}[t]
\centering
\includegraphics[width=\columnwidth]{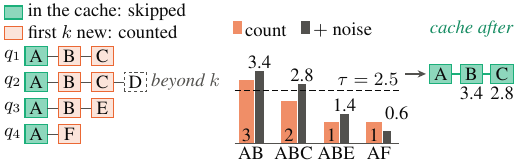}
\caption{Algorithm~\ref{alg:epoch-query} with $\kcap = 2$ and $\tau=2.5$; each box with an alphabet is a KV block. Queries keep their first $\kcap$ uncached prefixes (Lines~12--14), each is counted and noised (Lines~6--7), and those above $\thr$ join the cache (Line~8). The parameters ($\kcap$ and $\tau$) and the epoch size (number of participating queries) are unrealistically small for illustration.}
\label{fig:admission-example}
\end{figure}

\section{Differentially Private Cache Admission}
\label{sec:dp_admission}

\emph{\sysname-Query} provides query-level protection: using record-level DP,
it formally bounds what an adversary can infer about any single query from the state of the KV cache.

When queries are independent, \sysname-Query may be sufficient.
However, when consecutive queries are correlated---as is often the case for chatbot interactions or agentic workloads involving repeated queries from the same user---query-level protection may be insufficient.
This is because, even if the information revealed about each query is bounded, aggregating observations across many correlated queries can reveal information that is shared across them.

\emph{\sysname-User} provides the stronger guarantee of user-level protection by bounding what an adversary can infer about a user, or equivalently, about the collection of queries issued by that user. It adopts the user-level DP definition from Section~\ref{sec:bg_dp}.

\subsection{\sysname-Query}
\label{sec:sys_query}

\begin{algorithm}[t]
\caption{\sysname-Query prefix admission}
\label{alg:epoch-query}
\begin{algorithmic}[1]
\Require query set $\mathcal{Q}_e$; shared cache $S$; contribution cap $\kcap$;
         noise scale $\noise$; admission threshold $\thr$; block size $b$
\Ensure admitted prefixes and their noisy counts, $\Out_e$

\Procedure{AdmitPrefix}{$\mathcal{Q}_e,S,\kcap,\noise,\thr,b$}
    \State $\Out_e \gets \emptyset$

    \For{$q \in \mathcal{Q}_e$}
        \State $P_q \gets \Call{SelectPrefixes}{q,S,\kcap,b}$
    \EndFor

    \For{$\prefix \in \bigcup_q P_q$}
        \State $\cnt{\prefix} \gets |\{q : \prefix \in P_q\}|$
        \State $\noisycnt{\prefix} \gets \cnt{\prefix} + \Gauss(0,\noise^2)$
        \State \textbf{if} $\noisycnt{\prefix} > \thr$ \textbf{then}
            $\Out_e \gets \Out_e \cup \{(\prefix,\noisycnt{\prefix})\}$
    \EndFor

    \State \Return $\Out_e$
\EndProcedure

\Statex
\Procedure{SelectPrefixes}{$q,S,\kcap,b$}
    \State $P \gets \emptyset$
    \For{$\prefix \in \Call{Prefixes}{q,b}$}
        \State \textbf{if} $\prefix \notin S$ \textbf{then}
            $P \gets P \cup \{\prefix\}$
        \State \textbf{if} $|P| = \kcap$ \textbf{then break}
    \EndFor
    \State \Return $P$
\EndProcedure

\Statex
\Function{Prefixes}{$q,b$}
    \State \Return $(q_{1:b},q_{1:2b},\ldots,
        q_{1:\lfloor |q|/b \rfloor b})$
\EndFunction
\end{algorithmic}
\end{algorithm}

Algorithm~\ref{alg:epoch-query} describes \sysname-Query.
At each epoch $e$, \sysname-Query considers the queries that arrive during the epoch and their prefixes, and admits a subset of these prefixes into the shared cache.
We define an epoch by a fixed number of query arrivals, although other definitions, such as a fixed time interval, can also be used.

First, all prefixes from each query are extracted using the function \textsc{Prefixes}. We follow common designs~\cite{kwon2023vllm, zheng2024sglang}, which split each query into equal-sized blocks of $b$ tokens and consider prefixes at block granularity.
For example, the first $b$ tokens of a query form one prefix, then the first $2b$ tokens form the next prefix, and so on. Normally, all prefixes can be directly admitted into the shared prefix cache.

Instead, \sysname-Query sorts them by prefix length and considers only (at most) the shortest $k$ prefixes (Line~14) that are not already in the shared prefix cache (Line~13). $k$ is a hyperparameter that controls the privacy--utility tradeoff, which we discuss later in Section~\ref{sec:params}.
Then, the selected prefixes from all queries are combined (Line~5), and, for each prefix, the number of queries that contain it is counted (Line~6).
Finally, Gaussian noise $\mathcal{N}(0,\sigma^2)$ is added to each count (Line~7), and prefixes whose noisy counts exceed the threshold $\tau$ are admitted into the shared prefix cache together with their noisy counts as metadata (Lines~8--9).

Once the prefixes and their noisy counts are admitted into the shared prefix cache, the prefix-cache management algorithm must also be modified to account for the noisy selection algorithm. We discuss the corresponding changes in the prefix-cache management in Section~\ref{sec:cache_mgmt}.

Figure~\ref{fig:admission-example} illustrates \sysname-Query using a small example with four queries containing 3, 4, 3, and 2 blocks, respectively. Prefix consisting of only block A is already in the shared cache, while the remaining prefixes are not. Each query contributes to at most $k=2$ prefixes. Thus, $q_1$ contributes to A-B and A-B-C, while $q_2$ also contributes to A-B and A-B-C but not A-B-C-D because it has already reached the contribution cap (Figure~\ref{fig:admission-example}, left).
\sysname then adds Gaussian noise to each prefix count (Figure~\ref{fig:admission-example}, middle) and admits prefixes whose noisy counts exceed the threshold $\tau$. In this example, A-B and A-B-C are admitted (Figure~\ref{fig:admission-example}, right). A-B is contributed by three queries ($q_1$--$q_3$), while A-B-C is contributed by only two queries but is admitted because the added noise happens to increase its noisy count above the threshold.

\subsubsection{Intuition} The intuition behind is simple. If a prefix appears frequently across many queries (\emph{i.e.}, its count is high), then (1) caching it benefits a larger population of queries, and (2) revealing it has limited impact on the privacy of any single query, because the same prefix would likely have been admitted to the shared cache even without that query anyways.
Algorithm~\ref{alg:epoch-query} captures this intuition by counting how many queries contribute each prefix (Line~6) and admitting only prefixes whose counts exceed a threshold (Line~8).
The additional contribution cap $k$ (Line~14) and Gaussian noise (Line~7) makes the algorithm to provide a formal differential privacy guarantee instead of being an empirical defense.

\subsubsection{Privacy Guarantee}
Algorithm~\ref{alg:epoch-query} provides differential privacy protection for each query.

\begin{theorem}[Query-level privacy]
\label{thm:query-dp}
Define two query sets as neighboring if they differ by the addition or removal of a single query.
Suppose $\noise$ is chosen such that the Gaussian mechanism with $\ell_2$ sensitivity $\sqrt{\kcap}$ satisfies $(\eps,\dgauss)$-DP (Section~\ref{sec:bg_dp}), and $\thr$ is chosen such that
\[
\Pr\!\left[1+\mathcal{N}(0,\noise^2)>\thr\right]
\le 1-(1-\dtau)^{1/\kcap}.
\]
Then Algorithm~\ref{alg:epoch-query} satisfies $(\eps,\dgauss+\dtau)$-DP under this neighboring relation. We refer to this as \emph{query-level DP}.
\end{theorem}

The proof is straightforward, as Algorithm~\ref{alg:epoch-query} is an instance of the Gaussian sparse
histogram method from Google~\cite{google_thresholding_delta}.
When creating a histogram of prefixes (Line 6), each query contributes to at most $\kcap$ prefixes, and adding or removing one query changes at most $\kcap$ histogram
entries, each by at most one. This gives an $\ell_2$ sensitivity of
$\sqrt{\kcap}$. Thus, applying Gaussian noise with a sensitivity of $\sqrt{\kcap}$ and combining with sparse-release failure
probability gives the
$(\eps,\dgauss+\dtau)$-DP guarantee.
Note that better Gaussian sparse histogram methods exist~\cite{karrer2022exact}, but we use the simpler one, as the difference was small for our use case.
The full proof is given in Appendix~\ref{app:proofs}.

Under \sysname-Query, an adversary's ability to infer whether a specific query was present in an epoch is theoretically bounded, as discussed in Section~\ref{sec:bg_dp} and evaluated in Section~\ref{sec:q4}.
This naturally provides strong privacy protection for each query. For example, an attacker is limited in its ability to determine whether another user submitted a potentially sensitive prefix such as ``I am pregnant.''

\subsubsection{Why Is Popularity-based Admission Insufficient?}
Simply counting prefix occurrences and admitting prefixes whose counts exceed $\tau$ (without adding noise or providing a DP guarantee) may seem like a simpler alternative, but it is not safe.
An adversary can participate in the same epoch and submit crafted queries, so that the count of a target prefix is right below $\tau$. Then, as soon as another user submits a query containing the target prefix, its count exceeds the threshold, and it will be admitted to the shared prefix cache, revealing to the adversary that another query containing the target prefix was present.
\sysname-Query instead adopts a DP-based defense that provides a formal and operationally meaningful privacy guarantee for each query.
By appropriately choosing the parameters, \sysname-Query can precisely bound the adversary's success probability (Section~\ref{sec:q4}), and this guarantee holds against any adversary within the assumed threat model (Section~\ref{sec:threat}).

\subsection{\sysname-User}
\label{sec:sys_user}

\begin{algorithm}[t]
\caption{\sysname-User prefix admission}
\label{alg:epoch-user}
\begin{algorithmic}[1]
\Require query set $\mathcal{Q}_e$; user set $\mathcal{U}_e$; shared cache $S$;
         contribution cap $\kcap$; noise scale $\noise$;
         admission threshold $\thr$; block size $b$
\Ensure admitted prefixes and their noisy counts, $\Out_e$

\Procedure{AdmitPrefix}{$\mathcal{Q}_e,\mathcal{U}_e,S,\kcap,\noise,\thr,b$}
    \State $\Out_e \gets \emptyset$

    \For{$u \in \mathcal{U}_e$}
        \State $P_u \gets \Call{SelectUserPrefixes}{u,\mathcal{Q}_e,S,\kcap,b}$
    \EndFor

    \For{$\prefix \in \bigcup_u P_u$}
        \State $\cnt{\prefix} \gets |\{u : \prefix \in P_u\}|$
        \State $\noisycnt{\prefix} \gets \cnt{\prefix} + \Gauss(0,\noise^2)$
        \State \textbf{if} $\noisycnt{\prefix} > \thr$ \textbf{then}
            $\Out_e \gets \Out_e \cup \{(\prefix,\noisycnt{\prefix})\}$
    \EndFor

    \State \Return $\Out_e$
\EndProcedure

\Statex
\Procedure{SelectUserPrefixes}{$u,\mathcal{Q}_e,S,\kcap,b$}
    \State $P \gets \emptyset$
    \For{$q \in \mathcal{Q}_e : \Call{User}{q}=u$}
        \For{$\prefix \in \Call{Prefixes}{q,b}$}
            \State \textbf{if} $\prefix \notin S$ \textbf{then}
                $P \gets P \cup \{\prefix\}$
        \EndFor
    \EndFor
    \State \Return the $\min(\kcap,|P|)$ shortest prefixes in $P$
\EndProcedure
\end{algorithmic}
\end{algorithm}

\sysname-User provides a stronger, user-level DP guarantee.
Under \sysname-User, the adversary's ability to infer whether a specific user participated in an epoch is theoretically bounded.
Naturally, this also limits the adversary' ability to infer sensitive information about the user.

Algorithm~\ref{alg:epoch-user} summarizes how \sysname-User releases prefixes to the shared prefix cache. It closely follows \sysname-Query, with one important distinction: rather than allowing each query to contribute up to $k$ prefixes, \sysname-User limits each user from contributing to up to $k$ prefixes (Lines~11--15).
Even if the same user uses the same prefix in multiple queries, that prefix increases the count by at most one for that user (Line~6). Bounding contributions at the user level yields the stronger user-level DP guarantee.

\subsubsection{Privacy Guarantee}
The privacy analysis is identical to that of \sysname-Query, except that neighbors are now defined as query sets that differ by the addition or removal of all queries from a single user. We omit the proof because it is nearly identical to that of Theorem~\ref{thm:query-dp}.

\begin{theorem}[User-level privacy]
\label{thm:user-dp}
Suppose $\noise$ and $\thr$ are chosen as in Theorem~\ref{thm:query-dp}, but define two query sets as neighboring if they differ by the addition or removal of all queries from a single user. Under this neighboring relation, Algorithm~\ref{alg:epoch-user} satisfies $(\eps,\dgauss+\dtau)$-DP. We refer to this as \emph{user-level DP}.
\end{theorem}

\subsection{Relations Between Parameters}
\label{sec:params}
\sysname requires choosing three parameters: the contribution cap $k$, Gaussian noise scale $\sigma$, and admission threshold $\tau$.
We briefly discuss them below.

\head{Contribution cap $k$.}
$k$ determines the maximum number of prefixes that each query (\sysname-Query) or user (\sysname-User) can contribute to the count (Line 6 of Algorithms~\ref{alg:epoch-query} and \ref{alg:epoch-user}).
A larger $k$ allows more candidate prefixes, including longer prefixes, to be considered for admission, which can improve cache performance.
However, increasing $k$ increases the sensitivity, making the privacy ($\eps$, $\dgauss$) to weaken when other parameters stay the same, or requiring a larger Gaussian noise (larger $\sigma$) to maintain the same ($\eps$, $\dgauss$).
Increasing $k$ also increases $\dtau$ when the other parameters are fixed, as can be seen in Theorem~\ref{thm:query-dp}.

\head{Noise scale $\sigma$.}
The noise scale $\sigma$ determines the amount of noise added to each prefix count before it is compared against the admission threshold (Line~7 of Algorithms~\ref{alg:epoch-query} and~\ref{alg:epoch-user}).
A larger $\sigma$ can hurt performance because noisier counts make it harder to accurately identify prefixes that are frequently shared and useful to put into the cache.
On the other hand, increasing $\sigma$ strengthens the Gaussian privacy guarantee, yielding a smaller $\eps$ and $\dgauss$.
For a fixed $\tau$, increasing $\sigma$ also increases $\dtau$ (Theorem~\ref{thm:query-dp}).

\head{Admission threshold $\tau$.}
The admission threshold $\tau$ determines how large a prefix's (noisy) count must be for the prefix to be considered sufficiently popular and admitted to the shared prefix cache (Line~8 of Algorithms~\ref{alg:epoch-query} and~\ref{alg:epoch-user}).
A larger $\tau$ can hurt performance by rejecting prefixes that are genuinely popular and useful to cache, while a smaller $\tau$ increases the privacy failure probability $\dtau$ by making it more likely that a prefix with count one---which appears only in one of the neighboring query sets---is admitted to the shared cache, which is a sparse-release privacy failure~\cite{google_thresholding_delta}.

\head{Choosing the parameters.} The three parameters $k$, $\sigma$, and $\tau$ jointly determine the privacy parameters ($\eps$, $\dgauss$, and $\dtau$), while all three, together with the epoch length, affect system performance through a highly nonlinear relationship.
We choose these parameters by running an offline search on a proxy public dataset, so that the choice of these parameters do not reveal the sensitive online queries.
For a target privacy ($\eps$ and $\delta = \dgauss + \dtau$), we first choose a split between $\dgauss$ and $\dtau$ that that adds up to the target $\delta$ while minimizing $\tau$. Then, we sweep $\sigma$, $\kcap$, and the length of the epoch to find the configuration with the best cache hit rate. This heuristic does not necessarily maximize the cache hit rate; we adopt it for simplicity and leave more sophisticated parameter-selection strategies to future work.

\section{\texorpdfstring{\sysname}{DP-Prefix} System Design}
\label{sec:sys}

\begin{figure}[t]
    \centering
    \includegraphics[width=\columnwidth]{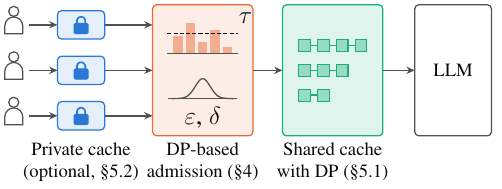}
    \caption{\sysname's system design around its DP-based admission.}
    \label{fig:architecture}
\end{figure}

Once the DP-based admission algorithm decides which prefixes to admit to the shared cache, together with their noisy counts ($\Out_e$ in Algorithms~\ref{alg:epoch-query} and~\ref{alg:epoch-user}), any subsequent computation must be based solely on these released prefixes and statistics to preserve the DP guarantee.
At the same time, the system can use these released information in an arbitrary way, and the DP guarantee is still preserved, thanks to DP's post-processing invariance (Section~\ref{sec:bg_dp_properties}).
In this section, we explain how the rest of the system is designed around the released information for maximum performance.
Figure~\ref{fig:architecture} summarizes the overall system.

\subsection{Prefix Cache Management}
\label{sec:cache_mgmt}

\sysname cannot adopt the simplest and most widely used LRU policy~\cite{kwon2023vllm, zheng2024sglang} because it must only use information released from the DP-based admission algorithm to manage the cache.
In other words, it must not maintain a separate metadata for implementing LRU.
Instead, \sysname adopts a popularity-based cache replacement policy, which prefers to retain prefixes that are popular, using the noisy count released from the admission algorithm.

One challenge is that a prefix's (noisy) count is not updated after a prefix enters the shared cache, because prefixes already present in the shared cache are skipped by the DP admission algorithm's counting procedure (\emph{e.g.}, Line~13 of Algorithm~\ref{alg:epoch-query}).
This is a deliberate design choice:
if cached prefixes were reconsidered in every epoch, their noisy counts could be refreshed, but they would consume the limited contribution budget $k$, reducing the number of uncached prefixes that can be considered for admission.

\begin{figure}[t]
    \centering
    \includegraphics[width=0.9\columnwidth]{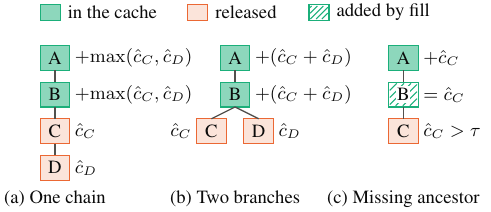}
    \caption{Updating the shared cache after new prefixes are admitted (each node represents a block).
    (a) When prefix A-B-C and A-B-C-D are added, existing ancestor prefixes (A and A-B) gets added by the the max of A-B-C and A-B-C-D's counts. (b) When prefix A-B-C and A-B-D are admitted, their ancestor gets added by the sum of their counts. (c) When prefix A-B-C was admitted but prefix A-B was not in the cache, it is added and inherits A-B-C's count.
    }
    \label{fig:ancestor_scores}
\end{figure}

\sysname uses newly admitted prefixes and their noisy counts as an indirect signal of the continued popularity of prefixes already in the cache.
Consider the examples in Figure~\ref{fig:ancestor_scores}, where A, B, C, and D denote blocks in a prefix. Suppose prefixes A and A-B are already in the shared cache. If A-B-C is newly admitted with a certain count, then every access to A-B-C must also have accessed A and A-B. We therefore add the count of A-B-C to the running counts of A and A-B. If both A-B-C and A-B-C-D are admitted, their counts should not be added separately because accesses to A-B-C-D are already included in those to A-B-C; hence, we use their maximum (Figure~\ref{fig:ancestor_scores}(a)).
In contrast, if A-B-C and A-B-D are admitted, they represent distinct accesses through the common prefixes A and A-B, so both counts are added to those ancestors (Figure~\ref{fig:ancestor_scores}(b)).
Finally, even if A-B is absent from the cache, the admission of A-B-C provides evidence that A-B was also popular (but may have failed admission due to noise). \sysname therefore inserts A-B into the cache and initializes its count from that of A-B-C (Figure~\ref{fig:ancestor_scores}(c)).

These rules allow \sysname to track the continued popularity of prefixes that are already in the cache coarsely without directly tracking cache hits, which will break the DP guarantee.
Because both the admitted prefixes and their noisy counts are already part of the DP output, updating the popularity scores in this way is purely post-processing and incurs no additional privacy loss.

\subsection{Two-tier Cache Management}
\label{sec:two-tier}

One important limitation of the DP-based admission algorithm is that it can admit only prefixes that are sufficiently popular across queries or users. Prefixes that are truly private to a single user---\emph{e.g.}, that user's conversation history---are unlikely to be admitted to the shared cache.
While this is intentional for privacy, excluding such per-user prefixes from the cache entirely can hurt performance by preventing even intra-user prefix reuse, which is becoming increasingly important in multi-turn chatbot and agentic workloads.

\begin{figure}[t]
    \centering
    \includegraphics[width=\columnwidth]{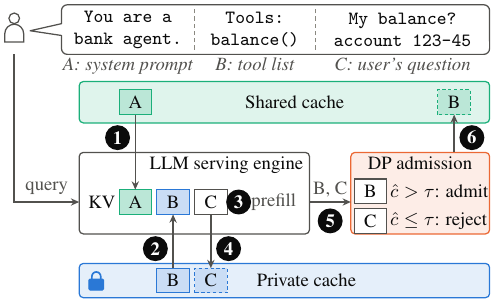}
    \caption{Overview of \sysname's two-tier cache management.}
    \label{fig:two_tier_cache_mgmt}
\end{figure}

To improve reuse for such private prefixes, we introduce a separate private cache for each user, when user identity is available (Figure~\ref{fig:two_tier_cache_mgmt}). The shared cache stores common prefixes selected by the DP-based admission algorithm, while each user's private cache stores prefixes that are not admitted to the shared cache.
This design is similar to systems that explicitly separate shared and private prefix caches (\emph{e.g.}, vLLM with optional per-user cache salt~\cite{vllm2025saltrfc}), but differ in two ways: (1) the decision to share a prefix is made automatically, instead of users' manually putting salt to their query; and (2) only part of the query can be put into the shared cache, unlike cache salt which allows or prevents sharing at a query granularity.

Figure~\ref{fig:two_tier_cache_mgmt} shows the flow with the per-user private cache.
When a query arrives, both
\textcircled{1} the shared cache and \textcircled{2} the user's private cache are searched.
\textcircled{3} KV states are reused for any prefix found in either cache, while the remaining portion of the prompt is computed through prefill.
\textcircled{4} The newly computed KV states are first inserted into the user's private cache, and
\textcircled{5} newly generated prefixes are passed to the DP-based admission algorithm (Section~\ref{sec:dp_admission}).
When the admission algorithm decides to release a prefix,
\textcircled{6} the prefix is inserted into the shared cache, and the shared-cache state is updated accordingly (Section~\ref{sec:cache_mgmt}).
This design can temporarily leave the same prefix in both the shared cache and a user's private cache.
\sysname removes such duplicates lazily: when a later query hits the same prefix in both caches, it reads the shared copy and removes the private one.

Alternatively, \sysname could immediately remove a prefix from all private caches as soon as it is admitted to the shared cache at step~\textcircled{6} (then, the private-cache insertion in step~\textcircled{4} can be merged into step~\textcircled{6} and performed only if the prefix is not admitted to the shared cache).
However, doing so would require tracking which users' private caches currently contain the prefix throughout the DP-based admission algorithm.
For our prototype, we instead adopt the simpler lazy-cleanup design, accepting short-lived duplication in exchange for lower implementation complexity.

\section{Implementation Details}
\label{sec:implementation}

\head{vLLM prototype.}
We implemented a prototype of \sysname on vLLM 0.19.1~\cite{kwon2023vllm}.\footnote{Our code is available at
\url{https://anonymous.4open.science/r/dp-prefix/}.}
We reuse vLLM's cache salt~\cite{vllm2025saltrfc} mechanism, which allows cache hit only between prefixes with the same salt. For each incoming prefix, we calculate two hashes, with and without per-user cache salt. Hashes with the salt is used to manage and look up the private cache (Section~\ref{sec:two-tier}), and hashes without the cache salt is used to run the DP-admission mechanism (Section~\ref{sec:dp_admission}) and look up the shared cache. This is similar to how existing systems support both shared and private caches~\cite{vllm2025saltrfc, addagada2026kvgov}, with the main difference being the shared cache is managed by the DP-admission mechanism.

Implementing the ancestor-aware cache management mechanism from Section~\ref{sec:cache_mgmt} requires each block in the shared cache to be aware of its ancestor blocks. This is straightforward in a radix-tree-based prefix cache (\emph{e.g.}, SGLang~\cite{zheng2024sglang}), because the tree structure explicitly maintains ancestor--descendant relationships.
For a block-based implementation in vLLM, we need to additionally tracks the ancestor--descendant relationship. Our prototype stores this extra metadata in a separate map.
The additional changes are comparatibly lightweight and does not add noticible latency or memory overheads.

\head{Simulator.}
In addition to real experiments with vLLM on published datasets, we conduct additional simulation-based experiments to cover a broader range of experiments.
We extended Vidur-Agent~\cite{kim2026characterization}, a trace-driven simulator for LLM agents that is built on top of Vidur~\cite{agrawal2024vidur}.
Vidur-Agent replays requests from a given trace and estimates serving latency under different system configurations (\emph{e.g.}, GPU types, number of GPUs, parallelism strategies, and \emph{etc.}) using a trained decision tree. On the \EvFidPairs{} runs that we repeated on two A100 GPUs (Section~\ref{sec:latency}), the measured and simulated hit rate differed only by 1.5\% on average.

\section{Evaluation}
\label{sec:evaluation}

We evaluate the following questions:
\begin{itemize}
  \item[\textbf{Q1}] Can \sysname increase the prefix hit rate over simpler defenses?
  \item[\textbf{Q2}] Can \sysname increase the TTFT and end-to-end latency over simpler defenses?
  \item[\textbf{Q3}] Can \sysname provide both formal and practical privacy improvements?
  \item[\textbf{Q4}] How does the performance change with various parameters?
  \item[\textbf{Q5}] Can \sysname provide both query-level and user-level privacy?
\end{itemize}

\subsection{Experimental Setup}
\label{sec:setup}

\subsubsection{Baseline Systems}
We compare \sysname against two baselines: (1) completely disabling cross-user sharing and using only per-user private caches, as recommended by vLLM~\cite{vllm2025cve46570} and OpenAI~\cite{openai2026promptcaching}, and (2) using a single shared cache with no privacy protection.
The first baseline provides the strongest privacy but sacrifices cross-user reuse, while the second maximizes cache reuse without providing privacy. We evaluate whether \sysname offers a principled trade-off between these two extremes.
We study two variants of \sysname. \sysname (shared-only) does not use a private cache tier (Section~\ref{sec:two-tier}) and targets settings where the server does not have access to user identifiers. \sysname (two-tier) additionally maintains a per-user private cache (Section~\ref{sec:two-tier}).

\subsubsection{System Configuration}
We mainly evaluate our result on the Vidur-Agent simulator described in Section~\ref{sec:implementation}, and additionally run a subset of the experiments on two NVIDIA A100 GPUs connected via NVLink, using tensor parallelism (TP) with degree 2 and chunked prefill~\cite{sarathi_serve}.
For caches that support conventional replacement policies (the baselines and the private tier of \sysname), we use LRU. The shared tier of \sysname instead uses the cache-management policy described in Section~\ref{sec:cache_mgmt}. For \sysname (two-tier), we gave 15\% of the total KV cache to the shared tier and the remaining 85\% to the private tier.
Any KV states evicted from the prefix cache are recomputed when needed again.
We use a common memory pool for all per-user private caches and the shared cache, following vLLM's cache-salt design~\cite{vllm2025saltrfc}.

\subsubsection{Datasets and Models}

\begin{table}[t]
\centering
\caption{Cross-user sharing in the candidate traces. We focus our evaluation on traces with high cross-user sharing.}
\label{tab:workloads}
\small
\begin{tabular}{@{}lr@{}}
\toprule
Trace & \begin{tabular}[b]{@{}r@{}}Shared by $\ge$10 users\end{tabular} \\
\midrule
\rowcolor{green!15}
Mooncake-ToolAgent~\cite{qin2025mooncake} & \ShareTenTool \\
\rowcolor{green!15}
RAGPulse~\cite{ragpulse2025} & \ShareTenRag \\
\rowcolor{green!15}
GAIA-MiroThinker~\cite{kim2026characterization} & \ShareTenMiro \\
\rowcolor{red!10}
Mooncake-Conversation~\cite{qin2025mooncake} & \ShareTenConv \\
\rowcolor{red!10}
ART-Chat (day 1)~\cite{artchat} & \ShareTenArt \\
\rowcolor{red!10}
WildChat-1M~\cite{zhao2024wildchat} & \ShareTenWild \\
\rowcolor{red!10}
OASST2~\cite{oasst2} & \ShareTenOasst \\
\bottomrule
\end{tabular}
\end{table}

If a dataset exhibits little cross-user reuse, simply disabling cross-user sharing is already near-optimal. We therefore focus on workloads with meaningful cross-user prefix reuse.
Table~\ref{tab:workloads} summarizes, for several popular LLM and agent traces, the fraction of block lookups for prefixes shared by at least 10 users.
Three traces exhibit substantial cross-user sharing: Mooncake-ToolAgent~\cite{qin2025mooncake} (Mooncake-TA), a production trace from Moonshot AI's Kimi serving system; RAGPulse~\cite{ragpulse2025}, a one-week trace of a university's question-answering chatbot that answers from the university's documents and web search; and GAIA-MiroThinker~\cite{kim2026characterization} (GAIA-MT), a trace of the open-source MiroThinker agentic harness~\cite{mirothinker} solving the GAIA benchmark~\cite{mialon2024gaia}.
We focus our evaluation on these three traces.
We use a block size of 512 tokens for Mooncake-ToolAgent, which is fixed by the granularity of the hashed prefixes released in the dataset and cannot be changed. For the other traces, we use 16-token blocks, which is vLLM's default.

\begin{figure}[t]
\centering
\includegraphics[width=\columnwidth]{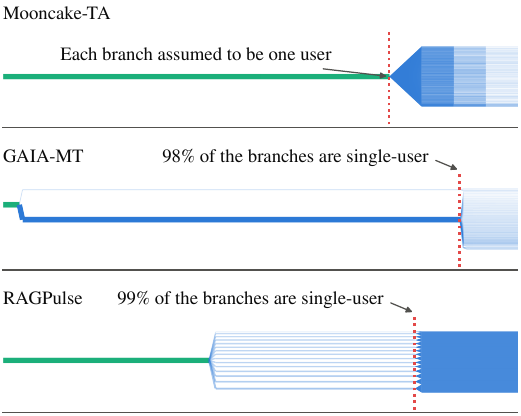}
\caption{
Visualization of query groups from each dataset and their prefix-sharing structure, with the prefix root on the left. Mooncake-TA does not contain user information, so we infer users by treating each branch after the dotted red line as a separate user. Applying the same heuristic to GAIA-MT and RAGPulse, where user information is available, shows that the inferred branches closely, though not perfectly, match the actual users.}
\label{fig:tree-users}
\end{figure}

While the GAIA-MiroThinker and RAGPulse include user information (or session information, which we use as user identifiers), Mooncake-ToolAgent does not provide such information. Because user identifiers are required for our two-tier cache and user-level DP experiments, we infer them from the structure of the trace.
Figure~\ref{fig:tree-users} visualizes groups of queries from each trace, showing how their prefixes overlap and diverge, with the prefix root starting from the left. As shown in Figure~\ref{fig:tree-users}(top), a group of queries in Mooncake-ToolAgent share a common prefix up to a distinct divergence point and then split into separate branches. We assume that this point marks the end of the shared prefix (\emph{e.g.}, a system prompt) and the beginning of user-specific content, and therefore treat each branch after the divergence as a separate user.

We validate this heuristic using the GAIA-MiroThinker and RAGPulse traces, where user information is available. Figures~\ref{fig:tree-users}(middle) and~\ref{fig:tree-users}(bottom) show similar divergence points, marked in red, and 98--99\% of the resulting branches contain queries from a single user. Although this proxy is not perfect, these results suggest that branch structure provides a reasonable approximation of user identity. We therefore apply the same heuristic to Mooncake-ToolAgent, yielding 18,795 inferred users.

We replay these traces on Qwen2.5-32B-Instruct~\cite{qwen25}, allowing us to evaluate the system performance of a similar model serving workloads with the same trace characteristics. The model supports a context length of up to 32,768 tokens, which is sufficient for all queries in GAIA-MiroThinker and RAGPulse. For Mooncake-ToolAgent, we drop the 3.1\% of queries that exceed this context-length limit.

\subsubsection{Privacy Parameters}

Unless stated otherwise, we used $\epsilon=1$ and $\delta=N^{-1.1}$, where $N$ is the number of requests for \sysname-Query and the number of users for \sysname-User. Choosing the $\delta$ accordingly is a common approach in DP-based systems~\cite{ponomareva2023dpfy}.
We used hyperparameters ($k$, $\tau$, and $\sigma$) that was chosen from the first 30\% of each trace and use the rest 70\% to evaluate them.

\subsection{Prefix Cache Hit Rate}
\label{sec:q1}

\begin{figure}[t]
\centering
\includegraphics[width=\columnwidth]{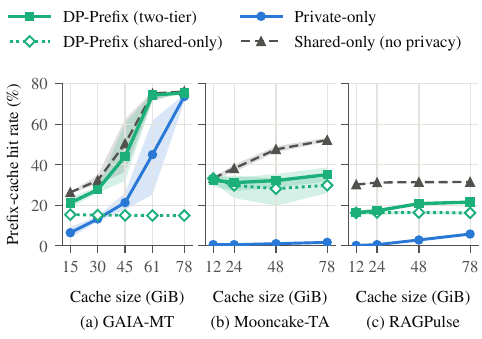}%
\caption{Prefix-cache hit rate in Vidur-Agent with various cache sizes. Lines are averaged across 5 seeds, and shaded area shows the range.
}
\label{fig:configs}
\end{figure}

\begin{figure}[t]
\centering
\includegraphics[width=\columnwidth]{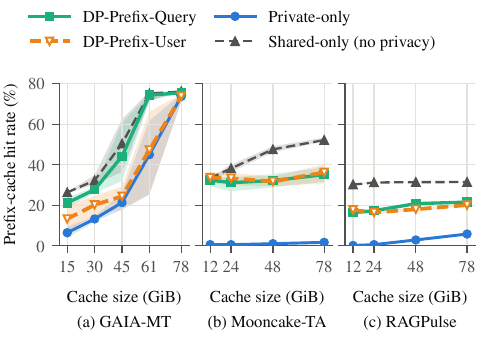}%
\caption{
Prefix-cache hit rate in Vidur-Agent with various cache sizes. Lines are averaged across 5 seeds, and shaded area shows the range.}
\label{fig:configs-user}
\end{figure}

\subsubsection{Benefits of \sysname}
First, we evaluate the prefix-cache hit rate of the baselines and \sysname-Query.
Figure~\ref{fig:configs} summarizes the results across different cache capacities.
Across datasets, \sysname behaves as expected: the two-tier design achieves a hit rate between the two baselines, trailing behind the maximally efficient no-privacy baseline (Shared-only) while outperforming the fully private baseline that disallows cross-user sharing (Private-only).

On the GAIA-MiroThinker trace (Figure~\ref{fig:configs}(a)), Shared-only achieves a cache hit rate of \EvHitMiroUngatedSmall\% with a 15\,GB cache, which increases to \EvHitMiroUngatedLarge\% as cache capacity grows.
Private-only starts much lower, at \EvHitMiroPrivateSmall\% with a 15\,GB cache, but eventually reaches a similar \EvHitMiroPrivateLarge\% with sufficient capacity (78\,GB).
This is because trace is relatively small (only 103 users), and 78\,GB is large enough for each user to retain enough prefixes in their private cache.
\sysname (two-tier) consistently lies between these two extremes: it improves the hit rate over Private-only by \EvGainMiroMin--\EvGainMiroMax\% across most cache sizes (except for 78\,GB), while trailing behind the no-privacy (Shared-only) baseline by only \EvTrailMiroMin--\EvTrailMiroMax\%.

Mooncake-ToolAgent and RAGPulse contain substantially more active users---18,795 and 3,990, respectively---making the effect of cross-user sharing more pronounced.
On these traces, Private-only never approaches the hit rate of Shared-only. With many active users sharing a constrained cache, private entries are frequently evicted by entries from other users, resulting in low hit rates of \EvHitToolPrivateMin--\EvHitToolPrivateMax\% on Mooncake-ToolAgent and \EvHitRagPrivateMin--\EvHitRagPrivateMax\% on RAGPulse.
In contrast, Shared-only achieves much higher hit rates---\EvHitToolUngatedMin--\EvHitToolUngatedMax\% on Mooncake-ToolAgent and \EvHitRagUngatedMin--\EvHitRagUngatedMax\% on RAGPulse, because it avoids storing duplicate prefixes separately for each user, albeit with no privacy protection.
\sysname (two-tier) again provides a middle ground. On Mooncake-ToolAgent and RAGPulse, it improves the hit rate over Private-only by \EvGainToolMin--\EvGainToolMax\% and \EvGainRagMin--\EvGainRagMax\%, respectively. Compared with Shared-only, \sysname trails by only \EvTrailToolTrailingMin--\EvTrailToolMax\% and \EvTrailRagMin--\EvTrailRagMax\%, respectively, while providing substantially stronger privacy guarantees.

Across all the traces and cache sizes, \sysname (two-tier) keeps on average \EvHitKeepAllMean\% of the Shared-only hit rate. At the largest cache size, it trails Shared-only by \EvTrailLargeLo--\EvTrailLargeHi{}\%.

\subsubsection{Impact of Private Tier}

Figure~\ref{fig:configs} also reports the hit rate of \sysname without the private-cache tier (\sysname (shared-only)). This variant targets settings where user identifier is unavailable and a per-user private cache therefore cannot be maintained, which is the case when the inference serving system is stateless~\cite{triton_model_execution}. Although such deployments may be less common, we include this setting for completeness. In this case, the Private-only baseline is not possible, and the only relevant baseline is Shared-only, which provides no privacy protection.

As expected, \sysname (shared-only) achieves a lower hit rate than Shared-only, but still maintains moderate hit rates of \EvHitMiroSharedDPMin--\EvHitMiroSharedDPMax\% on GAIA-MiroThinker, \EvHitToolSharedDPMin--\EvHitToolSharedDPMax\% on Mooncake-ToolAgent, and \EvHitRagSharedDPMin--\EvHitRagSharedDPMax\% on RAGPulse. Since per-user isolation is unavailable in this setting, these results show that \sysname can still retain useful cache reuse while providing a formal privacy guarantee.

\subsubsection{Query-level and User-level DP}

Figure~\ref{fig:configs} was from \sysname-Query. Figure~\ref{fig:configs-user} additionally shows the hit rate of \sysname-User.
\sysname-User only works well when there are enough users, because each user can only contribute to each prefix histogram by at most one, and there needs to be enough users in each epoch for the noisy histogram to pass $\tau$ (Section~\ref{sec:sys_user}).
As GAIA-MiroThinker have only 103 users, \sysname-User does not perform as well compared to \sysname-Query; \sysname-User's hit rate is between \EvUserMiroMin--\EvUserMiroMax\%, which is a few percent above the Private-only baseline.
For Mooncake-ToolAgent and RAGPulse, where there are lot more users, the hit rate of \sysname-User is close to \sysname-Query (\EvUserToolMin--\EvUserToolMax\% for Mooncake-ToolAgent, \EvUserRagMin--\EvUserRagMax\% for RAGPulse).

\subsection{TTFT and End-to-End Latency}
\label{sec:latency}

Next, we evaluate the impact of \sysname on time-to-first-token (TTFT) and end-to-end latency.
TTFT consists of queuing delay and prefill time.
Although prefill time itself varies only modestly across systems, a lower prefix-cache hit rate increases queuing delay significantly and therefore affects TTFT. This is because prefill is difficult to batch efficiently and is often processed one request at a time~\cite{sarathi_serve,distserve}. Thus, even when the difference in per-request prefill time is small, its accumulated effect on queuing delay can be much larger.
Under chunked prefill~\cite{sarathi_serve}, prefill also interferes with decode, so a lower prefix-cache hit rate can increase decode latency as well.

\begin{figure}[t]
\centering
\includegraphics[width=\columnwidth]{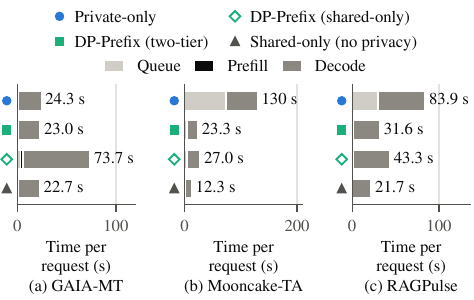}
\caption{Mean time per request at the largest cache size in Vidur-Agent and its breakdown. Averaged over 5 seeds.}
\label{fig:latency}
\end{figure}

\begin{figure}[t]
\centering
\includegraphics[width=\columnwidth]{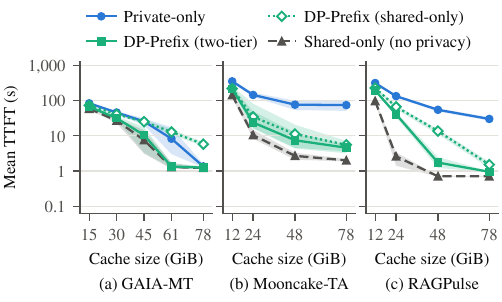}
\caption{Mean TTFT across cache size in Vidur-Agent. Lines are averaged across 5 seeds, and shaded area shows the range. Median and 95th-percentile TTFT show similar trends and are omitted for space.}
\label{fig:latency-ttft}
\end{figure}

\subsubsection{Simulated Results}
As shown in Figure~\ref{fig:latency}, \sysname (two-tier) again lies between the two baselines. Its end-to-end latency is \EvLatSpeedupMiro$\times$, \EvLatSpeedupTool$\times$, and \EvLatSpeedupRag$\times$ faster than Private-only baseline. The Shared-only baseline is only faster than \sysname by \EvLatGapMiro$\times$, \EvLatGapTool$\times$, and \EvLatGapRag$\times$ on end-to-end latency, which is the price paid by \sysname for its strong privacy protection.
For GAIA-MiroThinker, the benefit over Private-only remains minimal, again because the trace contains relatively few users.

Figure~\ref{fig:latency-ttft} shows how mean TTFT changes with cache size across the different systems.
Private-only, which disallows all cross-user sharing, has up to 77.16$\times$ higher mean TTFT than Shared-only.
\sysname (two-tier) closes much of the gap: it is \EvTtftMeanSpeedupMiro$\times$, \EvTtftMeanSpeedupTool$\times$ and \EvTtftMeanSpeedupRag$\times$ faster in terms of mean TTFT than the Private-only baseline at the largest cache size. On GAIA-MiroThinker, \sysname (two-tier) matches Shared-only on mean TTFT, and on Mooncake-ToolAgent and RAGPulse, Shared-only is only faster by \EvTtftMeanGapTool$\times$ and \EvTtftMeanGapRag$\times$. These results show that the cache-hit-rate improvements of \sysname translate into lower TTFT and end-to-end latency under a realistic serving setup.

\subsubsection{Real GPU Results}
\begin{figure}[t]
\centering
\includegraphics[width=\columnwidth]{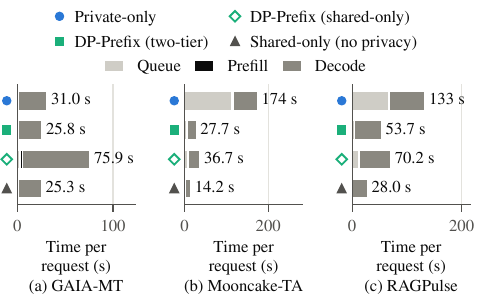}
\caption{Mean time per request at the largest cache size with real A100 GPUs and its breakdown. Averaged over 5 seeds. }
\label{fig:latency-a100}
\end{figure}

\begin{figure}[t]
\centering
\includegraphics[width=\columnwidth]{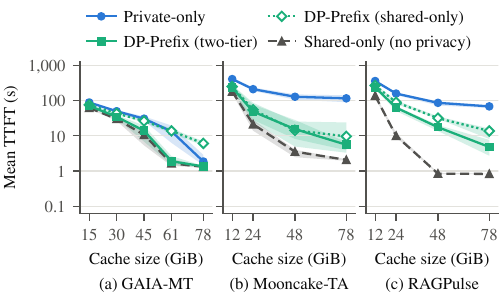}
\caption{Mean TTFT across cache size in real A100 GPUs. Lines are averaged across 5 seeds, and shaded area shows the range. Median and 95th-percentile TTFT show similar trends and are omitted for space. }
\label{fig:latency-ttft-a100}
\end{figure}

Figures~\ref{fig:latency-a100} and~\ref{fig:latency-ttft-a100} show the same experiments on two real A100 GPUs, for all three traces.
The trend matches the simulation: \sysname (two-tier) consistently outperforms Private-only, by up to \EvATtftMeanSpeedupLo--\EvATtftMeanSpeedupHi$\times$ in mean TTFT and \EvALatSpeedupLo--\EvALatSpeedupHi$\times$ in end-to-end latency, while trailing Shared-only by at most \EvATtftMeanGapLargeLo--\EvATtftMeanGapLargeHi$\times$ in mean TTFT and \EvALatGapLargeLo--\EvALatGapLargeHi$\times$ in end-to-end latency at the largest cache size.

\subsection{Parameter Sensitivity}
\label{sec:q3}

\begin{figure}[t]
\centering
\includegraphics[width=\columnwidth]{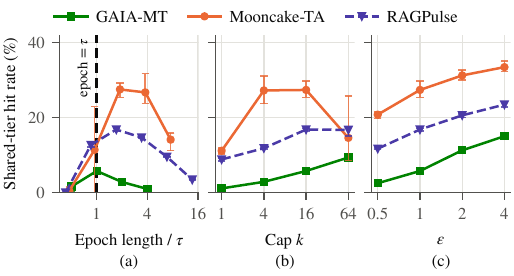}%
\caption{Hit rate of \sysname (shared-only) under various epoch lengths, $k$, and $\epsilon$.
Unless varied, $\kcap = 16$ and $\eps = 1$ were used. Error bars show the range over 3 seeds.}
\label{fig:epoch}
\end{figure}

Figure~\ref{fig:epoch} shows how the prefix-cache hit rate varies with the number of queries in one epoch (epoch length), contribution cap $\kcap$, and privacy parameter $\epsilon$. We report results for \sysname (shared-only), since the per-user private tier in \sysname (two-tier) can mask the impact of these parameter changes.

Figure~\ref{fig:epoch}(a) shows the effect of epoch length (the number of requests processed per epoch), relative to the admission threshold $\tau$. Running the DP admission mechanism too frequently is ineffective because a prefix generally needs contributions from at least roughly $\tau$ requests before it can be admitted; this regime is shown to the left of the vertical line. For Mooncake-ToolAgent and RAGPulse, an epoch length of about $2\tau$ performs best, while GAIA-MiroThinker favors a shorter epoch of about $\tau$.
Figure~\ref{fig:epoch}(b) shows how the hit rate changes with the contribution cap $\kcap$.
Mooncake-ToolAgent peaks between $k = 4$ and $k = 16$ and loses about half of its hit rate at $k = 64$; GAIA-MiroThinker keeps improving up to $k = 64$, while RAGPulse improves up to $k = 16$ and stays flat between 16 and 64.
This confirms that the best parameter setting depends on workload characteristics.
Figure~\ref{fig:epoch}(c) shows the effect of the privacy parameter $\epsilon$. As expected, weaker privacy protection (larger $\epsilon$) leads to higher cache hit rates.

\subsection{Privacy Evaluation}
\label{sec:q4}

\begin{figure}[t]
\centering
\includegraphics[width=\columnwidth]{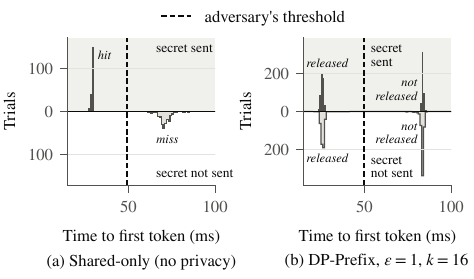}
\caption{TTFT observed by the attacker with different victim's behavior.
Without any defense (a), the TTFT clearly shows whether the victim user sent the victim prefix or not. With \sysname (b), the distribution of TTFT is similar regardless of the victim user's behavior.
}
\label{fig:attack}
\end{figure}

\begin{figure}[t]
\centering
\includegraphics[width=\columnwidth]{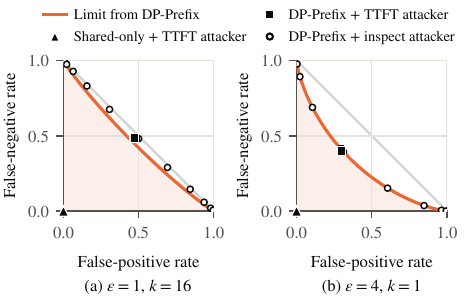}
\caption{Achieved FPR and FNR of two adversaries and the theoretical limit set by \sysname. Even the unrealistically powerful attacker (inspect attacker) cannot go below the limit set by \sysname. Without \sysname (Shared-only), the attacker can achieve near-perfect success rate (FPR and FNR near zero).}
\label{fig:attack-limit}
\end{figure}

\sysname provides a strong and interpretable privacy guarantee.
In particular, consider an attacker that observes the shared-cache state and attempts to infer whether a particular query (or a particular user, for \sysname-User) was present in an epoch. The privacy parameters of \sysname impose a theoretical limit on the attacker's achievable false-positive rate (FPR) and false-negative rate (FNR).

\subsubsection{Attack Setup}
We evaluate a powerful attacker that can issue an arbitrary number of queries and measure their TTFT (TTFT attacker) or directly inspect the shared cache state (inspect attacker) to determine whether a target prefix is present in the shared cache.
Inspect attacker is the unrealistically powerful attacker that serves as the ceiling of the TTFT attacker.
We deliberately test (often unrealistically) strong adversaries; weaker and more practical adversaries can only perform worse.

The attacker's goal is to determine whether a victim sends a query containing a particular target prefix (\emph{e.g.}, ``I am pregnant'').
At each epoch, the attacker repeatedly sends the target prefix so that its count is right below the admission threshold $\tau$. After the epoch ends, the attacker probes the same prefix and measures its TTFT (TTFT attacker) or directly inspect the shared cache (inspect attacker) to determine whether the prefix was admitted.
For each trial, we independently choose with 50\% probability whether the victim sends the target query, and repeat the experiment 1,000,000 times to estimate the attacker's FPR and FNR. We run the evaluation on an NVIDIA RTX 6000 Ada GPU using Qwen3-8B served with vLLM.

\subsubsection{Attacker Evaluation}
Figure~\ref{fig:attack} shows the TTFT attacker's observations with and without \sysname. Without \sysname (Shared-only, no privacy), the attacker observes a clearly lower TTFT when the victim sends the target prefix (Figure~\ref{fig:attack}(a)). With \sysname, the TTFT distributions are much more similar regardless of whether the victim sends the prefix (Figure~\ref{fig:attack}(b)).

Figure~\ref{fig:attack-limit} plots the attacker's FPR--FNR tradeoff together with the theoretical limit imposed by \sysname's privacy guarantee.
The attacker's achievable FPR and FNR is not a single pair of numbers: by changing its decision threshold, an attacker can trade one for the other.
The resulting attack performance therefore forms a tradeoff curve in the two-dimensional FPR--FNR plane. The diagonal line corresponds to perfect privacy. As privacy weakens, the achievable tradeoff curve bends toward $(0,0)$, allowing the attacker to reduce both types of error. Given the privacy parameters of \sysname, the limit an attacker can achieve (shown in orange line) can be computed using the Gaussian-DP analysis~\cite{dong2022gdp}; we omit the details for space.

Figure~\ref{fig:attack-limit} shows that, with $\epsilon=1$, the theoretical bound remains close to the perfect-privacy diagonal, whereas with $\epsilon=4$, it bends noticeably toward $(0,0)$. In both cases, the attacker's measured FPR--FNR tradeoff remains on or above the theoretical bound and never below.
These results demonstrate an important benefit of \sysname: its privacy guarantee has a concrete operational interpretation, directly bounding how accurately an attacker can infer whether another user's prefix was present.

\section{Conclusion}
\label{sec:conclusion}

\sysname shares a prefix across users only when a differentially private admission mechanism determines that doing so preserves the privacy of an individual query or user. This enables reuse of common prefixes across users, improving KV-state reuse while reducing cache memory overhead. Compared with a naive baseline that completely disables cross-user sharing, \sysname improves prefix-cache hit rate by up to \EvGainAllMax{}\%. Across the three traces, in simulation, these gains translate into \EvTtftMeanSpeedupLo$\times$--\EvTtftMeanSpeedupHi$\times$ lower mean TTFT and \EvLatSpeedupLo$\times$--\EvLatSpeedupHi$\times$ lower end-to-end latency. Compared to the baseline with no privacy, the privacy protection adds at most \EvTtftMeanGapHi$\times$ slowdown in mean TTFT, and at most \EvLatGapPct\% slowdown end-to-end, at the largest cache size.

\section*{Acknowledgments}
\label{sec:acknowledgments}

This work was partly supported by the U.S. National Science Foundation under awards No.~CNS-2349610 and CCF-2529883. Any opinions, findings, and conclusions or recommendations expressed in this material are those of the author(s) and do not necessarily reflect the views of the National Science Foundation.

\clearpage
\bibliographystyle{IEEEtran}
\bibliography{refs,vidur-refs}

\clearpage
\appendices
\crefalias{section}{appendix}
\crefalias{subsection}{subappendix}
\section{Proofs}
\label{app:proofs}

\begin{proof}[Proof of Theorem~\ref{thm:query-dp}]
Algorithm~\ref{alg:epoch-query} is an instance of the Gaussian sparse histogram mechanism~\cite{google_thresholding_delta}.
Each query contributes to at most $\kcap$ prefix counts. Therefore, adding or removing one query changes at most $\kcap$ histogram entries, each by at most one, giving an $\ell_2$ sensitivity of at most $\sqrt{\kcap}$.
For histogram entries that are present under both neighboring query sets, adding independent Gaussian noise with scale $\noise$ therefore satisfies $(\eps,\dgauss)$-DP.

Next, we need to consider prefixes that appear only in one of the two neighboring query sets. Any such prefix must be contributed only by the differing query and therefore has count one. It can affect the released output only if its noisy count exceeds the admission threshold $\thr$.
Let
$p=\Pr[1+\mathcal{N}(0,\noise^2)>\thr]$.
By the choice of $\thr$ in the theorem,
$p\le 1-(1-\dtau)^{1/\kcap}$.
Since the differing query contributes at most $\kcap$ such prefixes, and independent Gaussian noise is added to their counts, the probability that at least one of them is released is at most
\[
1-(1-p)^{\kcap}
\le
1-\left((1-\dtau)^{1/\kcap}\right)^{\kcap}
=
\dtau,
\]
which bounds the probability of the sparse-release privacy failure event.
Combining this sparse-release probability with the $(\eps,\dgauss)$ Gaussian privacy guarantee yields an overall $(\eps,\dgauss+\dtau)$-DP guarantee.
Any subsequent cache-management operation that depends only on the released prefixes and their noisy counts is post-processing and incurs no additional privacy loss.
\end{proof}

\end{document}